\documentclass[conference]{IEEEtran}
\IEEEoverridecommandlockouts

\usepackage{cite}
\usepackage{amsmath,amssymb,amsfonts}
\usepackage{graphicx}
\usepackage{booktabs}
\usepackage{textcomp}
\usepackage{subcaption}
\usepackage{comment}
\usepackage{diagbox}
\usepackage[table,xcdraw,dvipsnames]{xcolor}
\usepackage{todonotes}
\usepackage{float}
\usepackage{svg}
\usepackage{glossaries}
\usepackage{siunitx}
\usepackage{tabularx, booktabs, makecell}

\usepackage[nohyperlinks]{acronym}
\usepackage{longtable}
\acrodef{earfcn}[EARFCN]{E-UTRA Absolute Radio Frequency Channel Number}
\acrodef{omec}[OMEC]{Open Mobile Evolved Core}
\acrodef{atcll}[ATCLL]{Aveiro Tech City Living Lab}
\acrodef{mocn}[MOCN]{Multi Operator Core Network}
\acrodef{cv2x}[C-V2X]{Cellular Vehicle to Everything}
\acrodef{gbr}[GBR]{Guaranteed Bit Rate}
\acrodef{rtt}[RTT]{round trip time}
\acrodef{rat}[RAT]{Radio Access Technology}
\acrodef{rsrp}[RSRP]{Reference Signal Received Power}
\acrodef{dl}[DL]{Downlink}
\acrodef{ul}[UL]{Uplink}
\acrodef{sctp}[SCTP]{Stream Control Transmission Protocol}
\acrodef{ssl}[SSL]{Security Sockets Layer}
\acrodef{tcp}[TCP]{Transmission Control Protocol}
\acrodef{udp}[UDP]{User Datagram Protocol}
\acrodef{pfcp}[PFCP]{Packet Forwarding Control Protocol}
\acrodef{smo}[SMO]{Service Management and Orchestration}
\acrodef{ric}[RIC]{RAN Intelligent Controller}
\acrodef{teid}[TEID]{Tunnel Endpoint Identifier}
\acrodef{v2x}[V2X]{Vehicle-to-Everything}
\acrodef{af}[AF]{Application Function}
\acrodef{tac}[TAC]{Tracking Area Code}
\acrodef{tai}[TAI]{Tracking Area Information}
\acrodef{oai}[OAI]{OpenAirInterface}
\acrodef{osa}[OSA]{OpenAirInterface Software Alliance}
\acrodef{pdu}[PDU]{Protocol Data Unit}
\acrodef{cups}[CUPS]{Control and User Plane Separation}
\acrodef{ran}[RAN]{Radio Access Network}
\acrodef{cn}[CN]{Core Network}
\acrodef{an}[AN]{Access Network}
\acrodef{dn}[DN]{Data Network}
\acrodef{cu}[CU]{Control Unit}
\acrodef{du}[DU]{Distributed Unit}
\acrodef{ru}[RU]{Radio Unit}
\acrodef{oran}[Open-RAN]{Open Radio Access Network}
\acrodef{vnf}[VNF]{Virtual Network Function}
\acrodef{sba}[SBA]{Service Based Architecture}
\acrodef{sbi}[SBI]{Service Based Interface}
\acrodef{5g}[5G]{fifth generation}
\acrodef{gsm}[GSM]{Global System for Mobile communication}
\acrodef{gprs}[GPRS]{General Packet Radio Service}
\acrodef{umts}[UMTS]{Universal Mobile Telecommunication System}
\acrodef{lte}[LTE]{Long Term Evolution}
\acrodef{3gpp}[3GPP]{3rd Generation Partnership Project}
\acrodef{volte}[VoLTE]{Voice over LTE}
\acrodef{qos}[QoS]{Quality of Service}
\acrodef{qoe}[QoE]{Quality of Experience}
\acrodef{ue}[UE]{User Equipment}
\acrodef{ims}[IMS]{IP Multimedia Subsystem}
\acrodef{voip}[VoIP]{Voice over IP}
\acrodef{amf}[AMF]{Access and Mobility Management Function}
\acrodef{smf}[SMF]{Session Management Function}
\acrodef{pcf}[PCF]{Policy Charging Function}
\acrodef{udr}[UDR]{Unified Data Repository}
\acrodef{udm}[UDM]{Unified Data Management}
\acrodef{ausf}[AUSF]{Authentication Server Function}
\acrodef{nssf}[NSSF]{Network Slice Selection Function}
\acrodef{nrf}[NRF]{Network Repository Function}
\acrodef{bsf}[BSF]{Binding Support Function}
\acrodef{nas}[NAS]{Non-Access Stratum}
\acrodef{as}[AS]{Access Stratum}
\acrodef{pdcp}[PDCP]{Packet Data Convergence Protocol}
\acrodef{rlc}[RLC]{Radio Link Control}
\acrodef{mac}[MAC]{Medium Access Control}
\acrodef{pdn}[PDN]{Packet Data Network}
\acrodef{apn}[APN]{Access Point Name}
\acrodef{dnn}[DNN]{Data Network Name}
\acrodef{enb}[eNB]{eNodeB}
\acrodef{gnb}[gNB]{gNodeB}
\acrodef{ngenb}[NG-eNB]{Next Generation eNodeB}
\acrodef{engnb}[en-gNB]{enhanced gNodeB}
\acrodef{nr}[NR]{New Radio}
\acrodef{5gc}[5GC]{5G Core}
\acrodef{nf}[NF]{Network Function}
\acrodef{ngran}[NG-RAN]{Next Generation Radio Access Network}
\acrodef{rrc}[RRC]{Radio Resource Control}
\acrodef{rrm}[RRM]{Radio Resource Management}
\acrodef{up}[UP]{User Plane}
\acrodef{cp}[CP]{Control Plane}
\acrodef{sdn}[SDN]{Software-Defined Network}
\acrodef{gnbcu}[gNB-CU]{gNodeB Control Unit}
\acrodef{gnbdu}[gNB-DU]{gNodeB Distributed Unit}
\acrodef{gnbru}[gNB-RU]{gNodeB Radio Unit}
\acrodef{nsa}[NSA]{Non Standalone}
\acrodef{sa}[SA]{Standalone}
\acrodef{upf}[UPF]{User Plane Function}
\acrodef{sdf}[SDF]{Service Data Flow}
\acrodef{iupf}[I-UPF]{Intermediate - User Plane Function}
\acrodef{psa}[PSA]{PDU Session Anchor}
\acrodef{ng}[NG]{Next Generation}
\acrodef{cran}[C-RAN]{Cloud RAN}
\acrodef{vran}[vRAN]{virtualized RAN}
\acrodef{cots}[COTS]{Commercial Off The Shelf}
\acrodef{fdd}[FDD]{Frequency Division Duplex}
\acrodef{tdd}[TDD]{Time Division Duplex}
\acrodef{plmn}[PLMN]{Public Land Mobile Network}
\acrodef{snssai}[S-NSSAI]{Single Network Slice Selection Assistance Information}
\acrodef{sst}[SST]{Slice/Service Type}
\acrodef{sd}[SD]{Slice Differentiator}
\acrodef{qci}[QCI]{QoS Class Identifier}
\acrodef{5qi}[5QI]{5G QoS Identifier}
\acrodef{gtp}[GTP]{GPRS Tunnelling Protocol}
\acrodef{gtpu}[GTP-U]{GPRS Tunnelling Protocol User Plane}
\acrodef{gtpc}[GTP-C]{GPRS Tunnelling Protocol Control Plane}
\acrodef{mec}[MEC]{Multi-access Edge Computing}
\acrodef{nat}[NAT]{Network Address Translation}
\acrodef{ulcl}[ULCL]{Uplink Classifier}
\acrodef{bp}[BP]{Branching Point}
\acrodef{ssc}[SSC]{Session and Service Continuity}
\acrodef{bs}[BS]{Base Station}
\acrodef{dbs}[DBS]{Drone Base Station}
\acrodef{los}[LoS]{Line of Sight}
\acrodef{mimo}[MIMO]{Multiple-Input Multiple-Output}
\acrodef{ntn}[NTN]{Non-Terrestrial Networks}
\acrodef{poc}[PoC]{Proof of Concept}
\acrodef{rssi}[RSSI]{Received Signal Strength Indicator}
\acrodef{scp}[SCP]{Service Communication Proxy}
\acrodef{snr}[SNR]{Signal-to-Noise Ratio}
\acrodef{sinr}[SINR]{Signal-to-Interference and Noise Ratio}
\acrodef{iab}[IAB]{Integrated Access and Backhaul}
\acrodef{sdr}[SDR]{Software Defined Radio}
\acrodef{usrp}[USRP]{Universal Software Radio Peripheral}
\acrodef{uav}[UAV]{Unmanned Aerial Vehicle}
\acrodef{imt}[IMT]{International Mobile Telecommunications}
\acrodef{gs}[GS]{Ground Station}
\acrodef{uavbs}[UAV-BS]{Unmanned Aerial Vehicle - Base Station}
\acrodef{fso}[FSO]{Free Space Optics}
\acrodef{osc}[OSC]{O-RAN Software Community}
\acrodef{cdn}[CDN]{Content Distribution Network}
\acrodef{ota}[OTA]{Over-The-Air}
\acrodef{nearrtric}[Near-RT RIC]{Near-Real-Time RIC}
\acrodef{kpi}[KPI]{Key Performance Indicator}
\acrodef{ml}[ML]{Machine Learning}
\acrodef{sip}[SIP]{Session Initiation Protocol}
\acrodef{vonr}[VoNR]{Voice over New Radio}
\acrodef{hss}[HSS]{Home Subscriber Server}
\acrodef{icscf}[I-CSCF]{Intermediate-CSCF}
\acrodef{pcscf}[P-CSCF]{Proxy-CSCF}
\acrodef{cscf}[CSCF]{Call Session Control Function}
\acrodef{scscf}[S-CSCF]{Serving-CSCF}
\acrodef{ipfs}[IPFS]{InterPlanetary File System}
\acrodef{onf}[ONF]{Open Networking Foundation}
\acrodef{sdran}[SD-RAN]{Software Defined RAN}
\acrodef{m5gpg}[M5GPG]{MOSAIC5G Project Group}
\acrodef{nef}[NEF]{Network Exposure Function}
\acrodef{vanet}[VANET]{Vehicular ad-hoc Network}
\acrodef{obu}[OBU]{Onboard Unit}
\acrodef{rsu}[RSU]{Roadside Unit}
\acrodef{vru}[VRU]{Vulnerable Road User}
\acrodef{iot}[IoT]{Internet of Things}
\acrodef{lpwan}[LPWAN]{Low Power Wide Area Network}
\acrodef{mmtc}[mMTC]{massive Machine Type Communications}
\acrodef{ppdr}[PPDR]{Public Protection and Disaster Relief}
\acrodef{urllc}[URLLC]{Ultra-Reliable Low-Latency Communication}
\acrodef{embb}[eMBB]{Enhanced Mobile Broadband}
\acrodef{prb}[PRB]{Physical Resource Block}
\acrodef{npn}[NPN]{Non-Public Network}
\acrodef{cam}[CAM]{Cooperative Awareness Message}
\acrodef{bsm}[BSM]{Basic Safety Message}
\acrodef{denm}[DENM]{Decentralized Environmental Notification Message}
\acrodef{tsn}[TSN]{Time Sensitive Network}
\acrodef{lbo}[LBO]{Local Breakout}
\acrodef{hr}[HR]{Home Routed}
\acrodef{sdap}[SDAP]{Service Data Adaptation Protocol}
\acrodef{sepp}[SEPP]{Security Edge Protection Proxy}
\acrodef{pdr}[PDR]{Packet Detection Rule}
\acrodef{far}[FAR]{Forwarding Action Rule}
\acrodef{qer}[QER]{Quality Enforcement Rule}
\acrodef{rcs}[RCS]{Rich Communication Services}
\acrodef{rtp}[RTP]{Real-Time Transport Protocol}
\acrodef{pcc}[PCC]{Policy and Charging Control}
\acrodef{capif}[CAPIF]{Common API Framework for 3GPP northbound APIs}
\acrodef{nwdaf}[NWDAF]{Network Data Analytics Function}
\acrodef{ar}[AR]{Augmented Reality}
\acrodef{mar}[MAR]{Mobile Augmented Reality}
\acrodef{qfi}[QFI]{QoS Flow Identifier}
\acrodef{rnti}[RNTI]{Radio Network Temporary Identifier}
\acrodef{imsi}[IMSI]{International Mobile Subscriber Identity}
\acrodef{b5g}[B5G]{Beyond-5G}
\acrodef{naas}[NaaS]{Network-as-a-Service}
\acrodef{gsma}[GSMA]{Global System for Mobile Communications Association}
\acrodef{rnaa}[RNAA]{Resource-owner-aware Northbound API Access}
\acrodef{csp}[CSP]{Communication Service Provider}
\acrodef{oda}[ODA]{Open Digital Architecture}
\acrodef{napp}[nApp]{Network Application}
\acrodef{sla}[SLA]{Service Level Agreement}
\acrodef{vae}[VAE]{Vertical Application Enabler}
\acrodef{seal}[SEAL]{Service Enabler Architecture Layer}
\acrodef{sdk}[SDK]{Software Development Kit}
\acrodef{etsi}[ETSI]{European Telecommunications Standards Institute}
\acrodef{ndt}[NDT]{Network Digital Twin}
\acrodef{dt}[DT]{Digital Twin}
\acrodef{mcx}[MCX]{Mission Critical Services}
\acrodef{qod}[QoD]{Quality-on-Demand}
\acrodef{ti}[TI]{Traffic Influence}
\acrodef{api}[API]{Application Programming Interface}
\acrodef{oss}[OSS]{Operating Support Systems}
\acrodef{bss}[BSS]{Business Support Systems}
\acrodef{ngw}[NGW]{Northbound Gateway}
\acrodef{sgw}[SGW]{Southbound Gateway}
\acrodef{uri}[URI]{Uniform Resource Identifier}
\acrodef{dnai}[DNAI]{Data Network Access Identifier}
\acrodef{mqtt}[MQTT]{Message Queuing Telemetry Transport}
\acrodef{jwt}[JWT]{JSON Web Token}
\acrodef{dpl}[DPL]{Default Priority Level}
\acrodef{pdb}[PDB]{Packet Delay Budget}
\acrodef{per}[PER]{Packet Error Rate}

\usepackage{amssymb}
\usepackage{pifont}
\usepackage{tikz} 
\usetikzlibrary{arrows.meta,fit}

\usepackage{multirow}
\usepackage{algorithm}
\usepackage{algpseudocode}
\usepackage{hyperref}
\usepackage{cleveref}

\algrenewcommand\algorithmicindent{0.75em}
\usepackage{threeparttable}

\hypersetup{
    colorlinks=false,
    hidelinks=true,
    linkcolor=blue,
    filecolor=magenta,      
    urlcolor=cyan}

\newcommand*\circled[1]{%
    \tikz[baseline=(char.base)]{%
        \node[
            circle,
            fill=black,
            text=white,
            font=\scriptsize\bfseries,
            inner sep=0pt,
            outer sep=0pt,
            minimum size=4.5mm
        ] (char) {\makebox[0pt][c]{#1}};
    }%
}

\begin{document}
\bibliographystyle{IEEEtran}

\title{A Scalable Mobility-Aware Network Digital Twin for Full-Stack Beyond 5G Experimentation}

\author{
\IEEEauthorblockN{
João Su\IEEEauthorrefmark{1}\IEEEauthorrefmark{2}, 
Pedro Valente\IEEEauthorrefmark{1}\IEEEauthorrefmark{2}, 
Pedro Rito\IEEEauthorrefmark{1}\IEEEauthorrefmark{2}, 
Duarte Raposo\IEEEauthorrefmark{1}, 
Susana Sargento\IEEEauthorrefmark{1}\IEEEauthorrefmark{2}\\
}
\IEEEauthorblockA{\IEEEauthorrefmark{1}Instituto de Telecomunica\c{c}\~{o}es, 3810-193 Aveiro, Portugal}
\IEEEauthorblockA{\IEEEauthorrefmark{2}DETI, University of Aveiro, 3810-193 Aveiro, Portugal}
}

\maketitle

\begin{abstract}
Realistic experimentation in urban 5G networks requires accounting for the interaction between user mobility, radio conditions, and network behavior. This paper proposes a Network Digital Twin (NDT) that combines realistic urban mobility representation with full-stack 5G emulation using an SDR-based infrastructure. The proposed solution adopts a User Equipment (UE) virtualization approach to enable individual service emulation while addressing the challenges of coordinating simulated users, managing constrained emulation resources, and correlating measurements across network components. A lifecycle orchestration mechanism assigns individual mobility trajectories and traffic services to logical UEs, enabling their sequential execution over a finite pool of reusable emulated UEs. A cross-source measurement pipeline resolves radio identities and allocates network measurement processes to individual logical UEs through timestamped assignment intervals. The platform is evaluated using a multi-cell Beyond 5G Standalone testbed, demonstrating horizontal position deviations between SUMO and the UEsimbox within 2.27\,m for 95\% of observations and measurement-triggered handovers across four New Radio (NR) cells. The orchestration mechanism successfully executes 10,000 logical UEs using 64 emulated UEs without detected assignment inconsistencies, achieving an approximately sixfold execution speedup for a population of 1,000 logical UEs when increasing the available emulated UEs from 8 to 64.
\end{abstract}



\section{Introduction}
\label{sec:introduction}

\acp{ndt} have emerged as a promising approach to support the analysis and management of communication networks through digital representations of their behavior~\cite{ITUY3092}, supporting controlled experimentation through the combination of simulation and emulation technologies~\cite{3GPP28561}. 
In urban environments, the interaction between user mobility and network behavior is particularly important to understand the performance of communication infrastructures; this has been explored to reproduce dynamic transportation scenarios and investigate their implications for connected services~\cite{marchetta2025network}. However, realistic network experimentation also requires accounting for the radio conditions experienced by users as they move through the environment. Li et al.~\cite{li2025propagation} demonstrate the importance of accurate propagation modeling in reproducing the electromagnetic characteristics of operational 5G networks, emphasizing the role of radio channel representation in \acp{ndt}.

The choice of network emulation technologies further influences the behavior that can be reproduced experimentally. Rouili et al.~\cite{rouili2024testbeds} demonstrated significant differences between software-based 5G simulation, and SDR-based deployments, particularly regarding the representation of radio constraints. These limitations are relevant to mobility-aware \ac{ndt} environments, where variations in user position should influence radio conditions and the resulting network measurements. Although experimental 5G platforms provide increasingly sophisticated capabilities, their practical integration introduces additional challenges associated with execution coordination and interoperability~\cite{herrera2026oran}.

Building on our earlier SUMO--UERANSIM platform~\cite{VALENTE2026108550}, this paper proposes a mobility-aware \ac{ndt} environment that couples urban trajectories to the AMARI UE Simbox E Series (hereafter, UEsimbox), providing full-stack \ac{ue} emulation and mobility, and a configurable radio channel. The approach must coordinate a finite pool of emulated \acp{ue} with successive simulated users, their traffic services, and measurements collected from both the UEsimbox and connected \acp{gnb}. In particular, reusing an emulated \ac{ue} makes its identifier insufficient to determine which simulated user produced a measurement.
We address these coordination and allocation problems through the following contributions:
\begin{enumerate}
    \item A mobility integration that translates SUMO trajectories into position, speed, and direction updates for Amarisoft emulated \acp{ue}.

    \item A lifecycle orchestration mechanism that assigns distinct mobility profiles and traffic services to logical \acp{ue}, executes their traffic in \ac{ue}-specific network namespaces, and sequentially reuses a finite pool of emulated \acp{ue} after confirmed power-off.

    \item A measurement pipeline that correlates \ac{ue}-side and gNB-side observations with logical users using radio identities and timestamped assignment intervals, preserving allocation across sequential \ac{ue} reuse.
\end{enumerate}

Experimental results demonstrate horizontal mobility deviations within 2.27\,m for 95\% of observations and the successful execution of 10,000 logical \acp{ue} using 64 emulated \acp{ue} without detected assignment inconsistencies. Furthermore, the proposed \ac{ndt} enables the spatial identification of frequent handover locations, coverage limitations, and capacity constraints under varying traffic demands.

This paper is organized as follows. \Cref{sec:related_work} reviews related work. \Cref{sec:system_design} presents the proposed system design, and \autoref{sec:implementation} details its implementation, lifecycle orchestration, and telemetry correlation pipeline. \Cref{sec:testbed} describes the 5G SA hardware testbed and methodology, while \autoref{sec:results} presents the evaluation results. Finally, \autoref{sec:conclusion_and_future_work} concludes the paper and outlines future work.


\section{Related Work}
\label{sec:related_work}



This section reviews \acp{ndt} developed for 5G/6G smart city and mobility scenarios, then discusses implementations based on physical 5G equipment and full-stack \ac{ue} emulation, and concludes by identifying the gap addressed in this work.

The study in~\cite{11130513} examines the role of \acp{dt} for 5G and future 6G networks in managing increasingly complex and heterogeneous network environments. It identifies practical challenges, particularly maintaining synchronization between physical and digital environments under dynamic network conditions. In~\cite{10746401}, a high-fidelity digital twin of an indoor 5G \ac{ota} testbed was developed, validating its radio propagation model against measurements collected from a mobile \ac{ue}. The resulting twin supports network coverage estimation, capacity planning, and \ac{ndt}-assisted mobility optimization. Unlike this approach, the present work employs parametric channel emulation, allowing radio conditions to be reproduced without requiring a three-dimensional model of the urban environment.
An end-to-end wireless \ac{dt} integrating OpenAirInterface with SUMO~\cite{sumo} mobility and Sionna ray-tracing propagation models was presented in~\cite{11196760} to reproduce 5G network conditions in urban environments. It incorporates near-real-time network monitoring, enabling the analysis of radio performance as users move through different propagation conditions. Its evaluation focuses on radio performance along selected vehicle trajectories. 



Previous work~\cite{VALENTE2026108550} proposed a mobility-aware \ac{ndt} integrating SUMO, UERANSIM~\cite{ueransim} and Kubernetes to investigate the impact of urban mobility on 5G network behavior, including road closures and changes in traffic circulation. 
However, UERANSIM abstracts the radio interface, preventing the evaluation of mobility-dependent radio propagation and link performance, which motivates the radio-aware experimental platforms discussed next. 


Radio-aware experimentation has been pursued through physical 5G equipment and commercial \ac{ue} emulators. The work in~\cite{11096133} presented an \ac{ndt} integrating an Amarisoft-based physical 5G network with a digital environment built using Open5GS and UERANSIM. The implementation reproduces network topology and traffic behavior while supporting synchronization between the physical and digital environments. Focusing instead on automated \ac{ue} provisioning, the solution in~\cite{11244143} uses the Amarisoft UE Simbox platform to enable non-5G devices to access a 5G network through dynamically instantiated virtual \acp{ue}. It manages \ac{ue} provisioning and resource allocation while collecting control-plane and user-plane traffic for network analysis and dataset generation.
A cloud-native 5G experimental platform integrating Amarisoft UE Simbox and Callbox components with a containerized core network and end-to-end monitoring was presented in~\cite{https://doi.org/10.1049/ntw2.12095}. The platform supports automated network management and evaluates mobility-related radio variations through controlled receiver-gain adjustments. 


Large-scale hardware-in-the-loop experimentation is also supported by Colosseum~\cite{Colosseum2024}, which combines \ac{sdr} nodes with FPGA-based channel emulation. Its CaST toolchain~\cite{CaST2022} enables the generation of mobility-aware RF scenarios from ray-tracing models for subsequent emulation. Unlike this precomputed scenario approach, the proposed system dynamically updates a parametric channel model using SUMO-derived mobility information. 


Collectively, the reviewed studies demonstrate the integration of mobility simulation with radio-aware 5G experimentation, as well as the capabilities of commercial \ac{ue} emulation platforms for traffic generation and network monitoring. However, mobility-oriented approaches primarily investigate selected trajectories~\cite{11196760}, while practical \ac{ue} emulation platforms focus on controlled network experiments and resource management~\cite{11244143,https://doi.org/10.1049/ntw2.12095}. These approaches do not address the combined challenge of coordinating heterogeneous urban mobility with sequentially reused full-stack \acp{ue} while preserving measurement attribution across distinct simulated users. This work addresses this gap through an \ac{ndt} architecture integrating mobility orchestration, \ac{ue} lifecycle and namespace traffic management, and cross-source measurement correlation.


\section{System Design}
\label{sec:system_design}

The proposed \ac{ndt} must support successive simulated users over a limited pool of full-stack \acp{ue}, while preserving the association between their mobility, network activity, and collected measurements.

\subsection{UE Emulation and Channel Model}
\label{sec:ue-emulation}


As stated, the proposed system uses the AMARI UE Simbox E Series (UEsimbox), which provides full-stack \ac{ue} emulation with configurable radio conditions, and supports simultaneous connectivity to up to four cells across one or multiple gNBs, a limit imposed by its SDR hardware (\autoref{subsec:testbed-equipment}). 
The available license supports up to 64 simultaneously emulated \acp{ue}, establishing the concurrency limit considered in the system design.

The UEsim, UEsimbox's software stack, integrates a channel emulator in which emulated UEs and cell antennas are positioned using virtual \((x,y,z)\) coordinates. Based on their relative positions and the configured channel models, the emulator determines the propagation conditions of each \mbox{UE--cell} link, including path loss, noise, and optional fading~\cite{amarisoft_tech_academy}. This allows mobility to be reflected in radio measurements and, consequently, in network procedures such as handovers, without requiring any awareness of the virtual environment at the gNBs. The channel emulator does not incorporate building geometry or ray tracing, limiting its ability to reproduce the propagation characteristics of a specific physical environment.



To interact with the UEsim, Amarisoft provides a Remote API based on WebSocket and JSON, enabling the control of emulated \acp{ue} and the retrieval of network measurements. In particular, the \texttt{ue\_move} command enables the integration of external mobility information by dynamically updating the position, speed, and direction of each UE within the channel emulator.


\subsection{Simulated User Representation}
\label{sec:simulated_user}




SUMO is used to model user mobility over the urban road network, with each simulated user associated with a mobility profile and traffic service. Each simulated user is represented by a SUMO entity with a finite lifecycle, defined by its origin, destination, and route. This representation introduces two constraints: the UEsimbox license limits the number of simultaneously emulated \acp{ue}, while the finite lifecycle of SUMO entities requires successive simulated users to be introduced throughout the simulation.

To address the continuity limitation, the system introduces the concepts of \emph{physical UEs} and \emph{logical UEs}. A \emph{physical UE} denotes one of the \ac{ue} instances emulated by the UEsimbox, rather than a real device, and can be reused over time by different logical UEs during a simulation run. 
Within this reuse scheme, each \emph{logical UE} represents an independent simulated entity, defined by its own mobility profile, route through the simulated environment, and network traffic service. Sequential reuse allows the total number of logical \acp{ue} to exceed the number of available physical \acp{ue}, increasing the diversity of mobility trajectories and traffic services represented over time without exceeding the 64 \ac{ue} concurrency limit. 


\subsection{Challenges in Measurement and Correlation}
\label{sec:measurement-correlation}

The \ac{ndt} relies on measurements collected from the 5G network, \acp{gnb} and \acp{ue}, to characterize the conditions experienced in the simulation. 
Combining measurements from these sources introduces several challenges. The metrics exposed by 5G equipment are not represented through a common scheme, and depend on the corresponding vendor implementation; hence, they must be normalized before they can be jointly processed. Moreover, the different sources may identify the same \ac{ue} through different identifiers, requiring an additional correlation step to establish a common \ac{ue} identity across the collected data.

The logical \ac{ue} abstraction described in \autoref{sec:simulated_user} introduces a further identification challenge. As multiple logical \acp{ue} may sequentially reuse the same physical \ac{ue} during a simulation run, the physical \ac{ue} identifier alone is no longer sufficient to determine which simulated entity a measurement belongs to. All collected metrics must therefore be attributed to the logical \ac{ue} that was active on the corresponding physical \ac{ue} when it was produced.

\subsection{System Architecture}
\label{sec:system-arch}

\begin{figure}[]
    \centering
    \includegraphics[width=0.75\columnwidth]{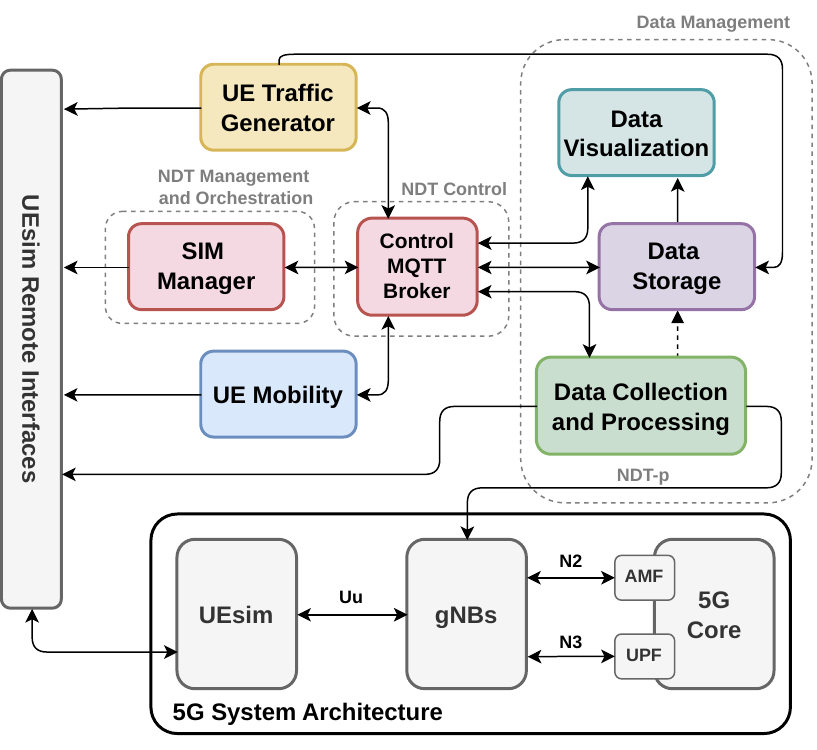}
    \caption{High-level architecture of the proposed NDT system.}
    \label{fig:architecture}
    \vspace{-3mm}
\end{figure}

The proposed system architecture is organized into modules, as illustrated in \autoref{fig:architecture}, with each one addressing a specific function of the \ac{ndt} workflow following ITU-T Y.3092~\cite{ITUY3092}: \ac{ndt} management and orchestration (\emph{SIM Manager}), data management (collection, persistence, and visualization), and mobility and traffic generation. At the coordination level, the \emph{SIM Manager} orchestrates the execution of each simulation run and maintains the configuration shared across the system. An MQTT broker (ITU-T's \ac{ndt} Control) provides the main \ac{ndt} communication control mechanism between the modules, supporting the exchange of system states between all components, and logical UE lifecycle events. 

The execution of simulated users is handled by the \emph{UE Mobility} and \emph{UE Traffic Generator} modules. The \emph{UE Mobility} module integrates SUMO with the UEsimbox, applying the mobility trajectories of logical UEs to their assigned physical UEs, while the \emph{UE Traffic Generator} reproduces their associated network activity through the corresponding 5G connections.

Network observability is provided by the \emph{Data Collection and Processing} module, which retrieves measurements from the UEsimbox and connected gNBs (ITU-T's NDT-p), performing the normalization and correlation described in \autoref{sec:measurement-correlation}. The resulting data is persisted by the \emph{Data Storage} module and exposed through the \emph{Data Visualization} module, enabling analysis at both simulation run and individual logical UE levels.

\section{Integrating 5G, Mobility and Output Data}
\label{sec:implementation}

Coordinating the proposed components requires synchronizing simulation execution, mobility updates, and network activity despite differences in their execution timing.

\subsection{Simulation Orchestration and Runtime Coordination}
\label{subsec:implementation_manager}


The centralized Manager is responsible for the orchestration of each simulation run, including scenario configuration, initialization, execution coordination, and termination, following the management functions described in ITU-T Y.3092~\cite{ITUY3092} and the lifecycle management capabilities of 3GPP TS 28.561~\cite{3GPP28561}. The run configuration is introduced in a YAML file defining parameters such as: the total number of logical UEs; data-source endpoints; simulation settings; the available traffic services; and module-specific options. 

As part of the initial run setup, the Manager assigns the logical UEs to the available physical \acp{ue}, and determines the mobility profile and traffic service associated with each logical UE. Let \(L\) denote the number of logical UEs and \(P\) the number of available physical UEs. The number of logical UEs allocated to physical UE \(P_j\) is
\begin{equation}
L_j =
\left\lfloor \frac{L}{P} \right\rfloor
+
\mathbf{1}\!\left[j \leq L \bmod P\right],
\qquad j=1,\ldots,P.
\label{eq:logical_ue_allocation}
\end{equation}

This allocation balances the number of logical \acp{ue} across the available physical \acp{ue}, and defines their execution order on each physical \ac{ue}. The static assignment provides reproducible execution queues for a given configuration and simulation seed, simplifying lifecycle coordination without requiring runtime reassignment. Once the assignment is established, the Manager assigns a mobility profile and traffic service to each logical \ac{ue}.

The Manager coordinates simulation execution through a state machine with four states: \emph{waiting-for-modules}, \emph{running}, \emph{error} and \emph{completed}. The \emph{waiting-for-modules} state acts as a synchronization barrier, allowing the run to transition to \emph{running} only after all required modules report readiness. Any \emph{error} or \emph{offline} report during initialization invalidates readiness and prevents this transition until the synchronization condition is restored.

During the \mbox{\emph{running}} state, the Manager starts the previously established schedule by sending a \emph{start} command for each available physical UE on the MQTT topic \texttt{/commands/logical-ue}, including the logical UE identifier, its physical UE assignment, selected traffic service, and the mobility profile.
Following the \emph{start} command, the lifecycle of each logical \ac{ue} is communicated through events published on the shared MQTT topic \texttt{/events/logical-ue}.  

These lifecycle events provide a common synchronization reference for the components involved in each logical \ac{ue} execution. Since a physical \ac{ue} may be reused across multiple logical \acp{ue}, the Manager uses the \emph{started} and \emph{finished} events to control its power state through the UEsim Remote API. Upon receiving a \emph{started} event, the Manager schedules a \texttt{power\_on} command after a configurable delay. When a \emph{finished} event is received, the Manager sends a \texttt{power\_off} command. 
The next logical \ac{ue} is scheduled only after both power-off confirmation and expiration of the configurable reuse interval, which begins when the preceding assignment finishes.

Finally, when all scheduled logical UEs have completed and the final physical UE power-off operations have finished, the Manager terminates the run and transitions the system to the \mbox{\emph{completed}} state. 

    \subsection{Mobility and Traffic Emulation}
\label{subsec:implementation_mobility}

To reproduce realistic UE movement within the \ac{ndt}, the UE Mobility module integrates SUMO with the UEsimbox. For each logical UE, SUMO generates the mobility trajectory, which is then applied to its assigned physical UE. The complete execution workflow is summarized in \mbox{\autoref{alg:ue-mobility-workflow}}, and explained as follows.

\begin{itemize}
    \setlength{\itemsep}{0pt}
    \setlength{\parsep}{0pt}
    \setlength{\topsep}{2pt}

    \item \underline{L.1--3}: The module loads its
    configuration, reports readiness, and waits for
    the simulation to start.

    \item \underline{L.5--8}: Each Manager start command
    triggers deterministic route generation using the
    simulation seed and logical \ac{ue} identifier.
    The resulting SUMO entity is associated with its
    assigned physical \ac{ue}.

    \item \underline{L.10--19}: SUMO advances in fixed
    \qty{1}{\second} steps, retrieving each entity's position and
    motion parameters through TraCI. Coordinates are
    converted to a local ENU frame using the simulation
    GPS anchor, while speed, heading, and slope are
    adapted to the UEsim representation. Movement
    updates are transmitted through \texttt{ue\_move},
    with the UEsimbox updating positions between steps
    based on the last reported movement parameters.

    \item \underline{L.21--23}: A \emph{started} event
    is published following the initial movement WebSocket
    exchange. 

    \item \underline{L.24--30}: Upon route completion,
    a final zero-speed movement update is queued,
    a \emph{finished} event is published, and the SUMO
    entity is removed.
\end{itemize}

\begin{algorithm}
\caption{UE Mobility execution workflow}
\label{alg:ue-mobility-workflow}
\scriptsize
\begin{algorithmic}[1]
\Require Manager control interface, SUMO network, UEsim endpoint

\State Perform initial setup and load run configuration $C$
\State Publish module state \emph{ready}
\State Wait until the system enters the \emph{running} state

\While{run is active}

    \ForAll{received Manager start commands $c$}
        \State $s \gets
            \Call{RouteSeed}
            {C.\mathit{simulationSeed},c.\mathit{logicalUeId}}$
        \State $r \gets \Call{GenerateRoute}{s}$
        \State Create SUMO entity $v$ on route $r$ for
            $c.\mathit{physicalUeId}$
    \EndFor

    \State Advance SUMO by one simulation step

    \ForAll{active SUMO entities $v$}
        \State $(x_s,y_s,z_s) \gets \Call{GetPosition3D}{v}$
        \State $(\mathit{speed},\mathit{heading},\mathit{slope})
            \gets \Call{GetMotion}{v}$

        \State $(\mathit{lon},\mathit{lat})
            \gets \Call{ConvertGeo}{x_s,y_s}$

        \State $m.\mathit{position} \gets
            \Call{GpsToEnu}
            {\mathit{lat},\mathit{lon},z_s,C.\mathit{gpsAnchor}}$
        \State $m.\mathit{speed} \gets 3.6\,\mathit{speed}$
        \State $m.\mathit{direction} \gets
            (90-\mathit{heading})\bmod 360$
        \State $m.\mathit{elevation} \gets \mathit{slope}$

        \State $\Call{SendMovementToUEsim}
            {v.\mathit{physicalUeId},m}$
    \EndFor

    \ForAll{first movement notifications for $v$}
        \State Publish \emph{started} event for $v$
    \EndFor

    \ForAll{entities $v$ that reached their destination}
        \State Send the final movement with zero speed
        \State Publish \emph{finished} event for $v$
        \State Remove $v$ from the active set
    \EndFor

    \State Wait for the remainder of the simulation-step interval

\EndWhile

\State Perform cleanup
\end{algorithmic}
\end{algorithm}

To complement mobility emulation, the Traffic Generator module orchestrates the data-plane activity associated with each logical UE. The assigned traffic service is executed in a dedicated Podman container, leveraging Podman's native support for attaching containers to existing Linux network namespaces. By using the namespace of the corresponding physical UE, the generated traffic is routed through its 5G connection.

Container execution is synchronized with the logical UE lifecycle. Upon receiving the Manager's \emph{start} command, the assigned service container is prepared using \texttt{podman create} and subsequently launched with \texttt{podman start} upon reception of the \emph{started} event. The container remains active until the \emph{finished} event is received, at which point it is removed using \texttt{podman rm}, terminating the associated traffic service.



\subsection{Data Collection and Correlation}
\label{subsec:implementation_data_collection}

\begin{figure}
    \centering
    \includegraphics[width=.95\columnwidth]{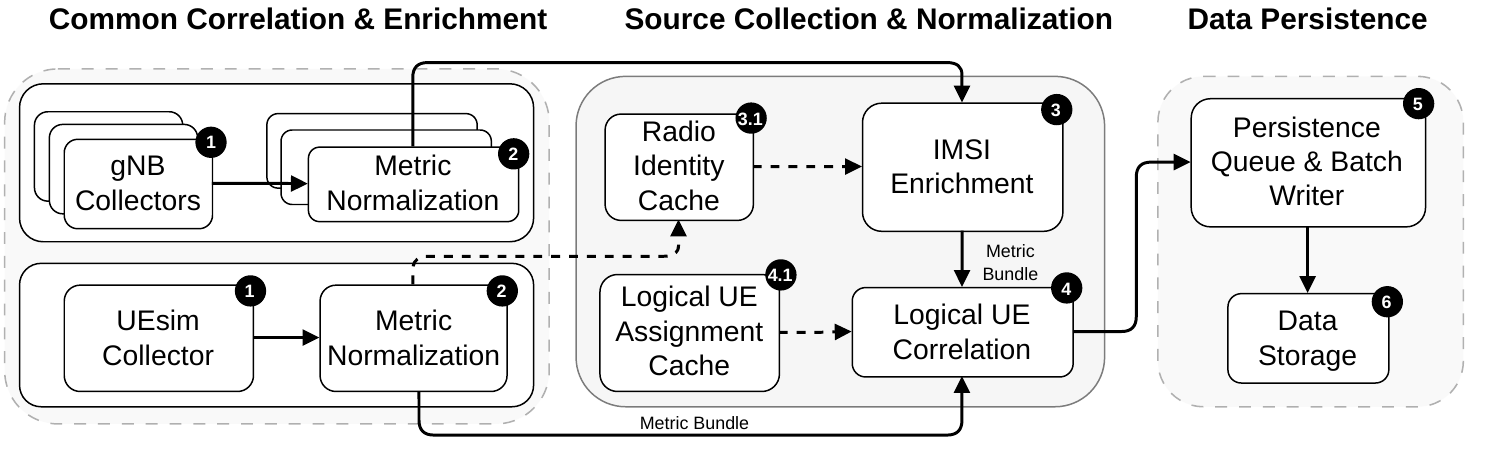}
    \caption{Data Collector metrics pipeline.}
    \label{fig:data-collector-pipeline}
    \vspace{-3mm}
\end{figure}

With realistic mobility and traffic generation established, the next objective is the collection and management of network data. This requires addressing the normalization and correlation challenges introduced in \autoref{sec:measurement-correlation}.
To support this process, the Data Collector is organized into three main pipeline stages: \emph{Source Collection \& Normalization}, \emph{Common Correlation \& Enrichment}, and \emph{Data Persistence}, as shown in \autoref{fig:data-collector-pipeline}.



In the \emph{Source Collection \& Normalization} stage, a dedicated collector is instantiated for each configured 5G source, retrieving measurements through its respective interface~\circled{1} and normalizing the collected parameters into a common internal representation~\circled{2}.
The resulting normalized measurements are organized into \emph{metric bundles}, representing the measurements associated with a single \ac{ue} at a given sampling instant. While UEsim measurements include the corresponding \ac{ue} identity and cell information, gNB measurements identify \acp{ue} through their \ac{rnti} and primary cell PCI~\circled{3}. To address this, during UEsimbox normalization, a radio identity cache is maintained using the current and previous measurement snapshots, mapping each observed (\ac{rnti}, PCI) pair to its \ac{imsi}~\circled{3.1}. This mapping is used to enrich gNB measurements, with unresolved samples temporarily buffered and retried before being discarded upon timeout. The resulting metric bundles are then forwarded to the common correlation queue~\circled{4}.


In parallel with the previously described pipeline, the Data Collector maintains a logical UE assignment cache based on the \emph{started} and \emph{finished} events described in~\autoref{subsec:implementation_mobility}. When a \emph{started} event is received, the information contained in the message is used to register the association between the logical UE and its assigned physical UE, using the event timestamp to mark the beginning of the assignment validity~\circled{4.1}. The corresponding \emph{finished} event marks the end of the assignment, defining a validity interval that can be represented as
\begin{equation}
A_i =
\left(
l_i, p_i,
[t_i^{\mathrm{start}}, t_i^{\mathrm{end}})
\right),
\label{eq:logical_ue_assignment_interval}
\end{equation}

\noindent where $l_i$ and $p_i$ denote the logical and physical UE identifiers, respectively, while $t_i^{\mathrm{start}}$ and $t_i^{\mathrm{end}}$ define the assignment validity interval. 

The metric bundles are forwarded to the common correlation queue, where the physical \ac{ue} identifier is derived from the \ac{imsi} contained in each bundle. Using this identifier and the bundle timestamp inherited from the original sample, the lifecycle cache is queried to identify the logical \ac{ue} with a valid assignment at that instant~\circled{4}. Bundles for which no valid assignment is found are temporarily buffered before being discarded, accommodating potential delays in the reception of lifecycle events. Previous assignments are also retained in the lifecycle cache, allowing measurements to arrive after a \emph{finished} event to be associated with the correct logical \ac{ue} if their timestamps fall within the corresponding assignment interval. For UEsim metric bundles containing position information, the corresponding geographic coordinates are also published over MQTT and later consumed by the Data Visualization module.


In the final \emph{Data Persistence} stage, the metric bundles enriched with the corresponding logical UE identifier are placed in a bounded persistence queue~\circled{5} and subsequently written in batches to the Data Storage module~\circled{6}.
The Data Collector also periodically retrieves global statistics from the UEsimbox and gNBs. Since these metrics do not require logical UE attribution, they bypass the correlation stage and are forwarded directly to the persistence queue after normalization.




\section{Testbed \& Methodology}
\label{sec:testbed}

\subsection{Testbed Equipment}
\label{subsec:testbed-equipment}

To evaluate the proposed NDT system, a 5G SA testbed was deployed around an AMARI UE Simbox E Series and three real gNBs. Two Amarisoft gNB licenses (AMARI NW600 and NW2000) are deployed on dedicated Minisforum hosts, each using an Ettus Research USRP X310 equipped with two UBX-160 daughterboards as the RF frontend. Each X310 is directly connected to its host through a dedicated 10\,GbE SFP+ interface. The third gNB is Amarisoft-based and uses a proprietary CableFree RF frontend integrated with its computing host.

The UEsimbox is equipped with two PCIe SDR cards, each comprising two independent RF chips, which expose four logical SDR interfaces, \texttt{sdr0} to \texttt{sdr3}. Since each interface is cabled to a single cell, this hardware limits the testbed to four cells, regardless of the number of gNBs available. 
It is connected through a dedicated Ethernet link to the Minisforum host running the NDT system. To support the execution of the \emph{UE Traffic Generator} module described in \autoref{subsec:implementation_mobility}, Amarisoft's Remote UE functionality is used to create a dedicated Linux network namespace for each emulated UE on the NDT host.

At the RF level, a cabled setup was adopted to provide controlled and reproducible radio conditions by avoiding uncontrolled propagation effects and external interference. The gNB using the NW600 license is connected to the UEsimbox through its UBX-160 daughterboards A and B, mapped to \texttt{sdr0} and \texttt{sdr1}, respectively. The CableFree frontend is connected through its main RF port to \texttt{sdr2}, while the gNB using the NW2000 license uses UBX-160 daughterboard A, connected to \texttt{sdr3}. To protect the RF frontends, attenuators with a total attenuation of 50\,dB are used on each RF path.

\begin{figure}
    \centering
    \includegraphics[width=.6\columnwidth]{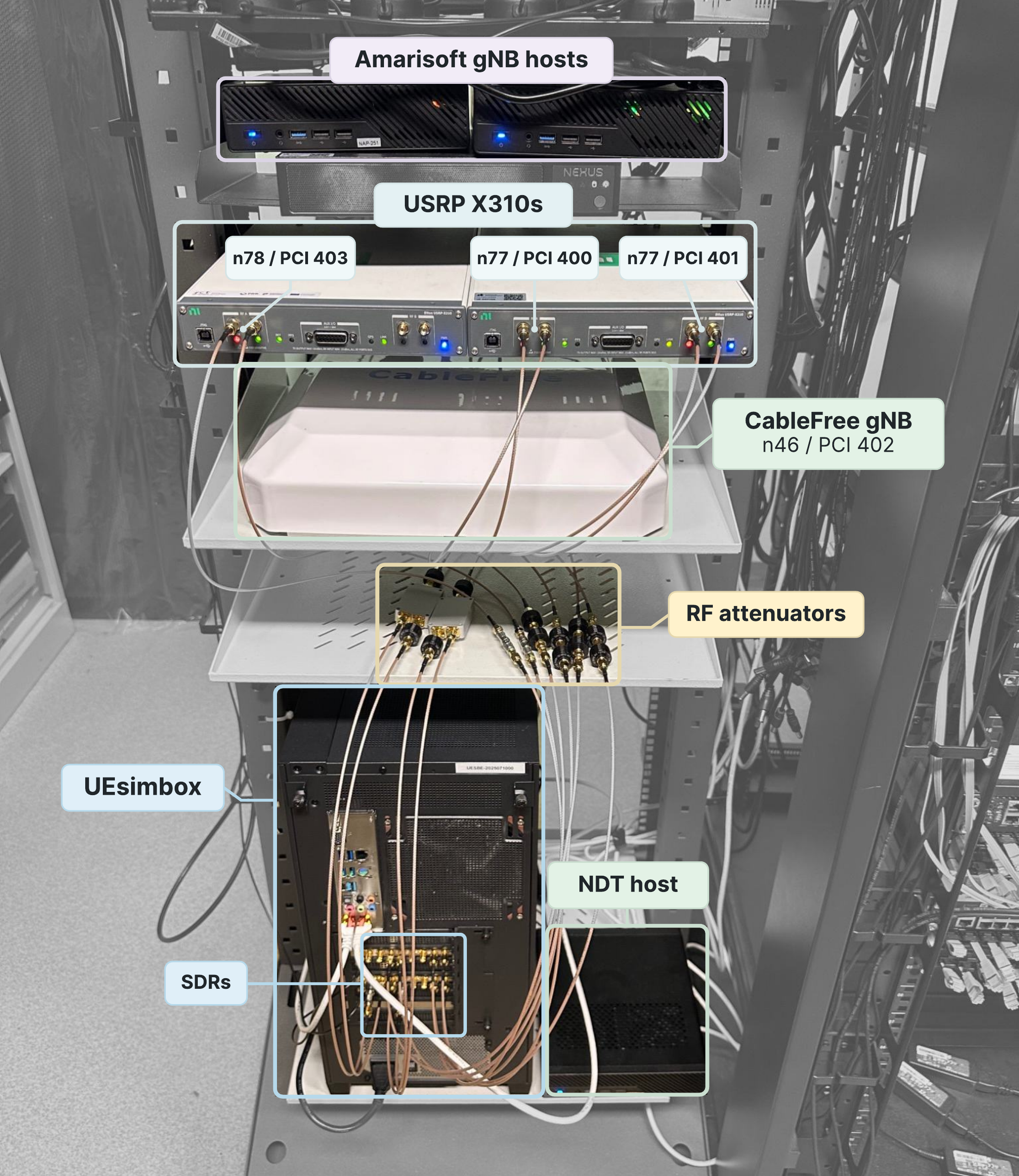}
    \caption{Physical testbed connections.}
    \label{fig:photograph}
    \vspace{-3mm}
\end{figure}

The rack-mounted testbed, with the RF cables and attenuators between the UEsimbox and gNBs, is shown in~\autoref{fig:photograph}.

\subsection{Channel emulator parameterization}
\label{subsec:channel-emulator-parameterization}

The channel emulator determines the path loss based on the UE--cell distance, and updates it as the \ac{ue} moves. By default, the UEsim adopts a 3GPP-based urban macrocell propagation model~\cite{amarisoft_tech_academy}, given by
\begin{equation}
    PL(d)=15.3+37.6\log_{10}(d),
    \label{eq:path-loss}
\end{equation}
where $d$ is the UE--cell distance in meters. 

For the downlink, the \texttt{ref\_signal\_power} parameter specifies the reference-signal transmit power considered by the channel emulator, matching the \texttt{ss-PBCH-BlockPower} advertised by the NR cell in SIB1. In this work, the antenna model is configured as \texttt{isotropic} and the channel model as \texttt{awgn}, allowing the simulated RSRP to be represented through the simplified link budget
\begin{equation}
    RSRP_{\mathrm{sim}} \approx P_{\mathrm{ref}} - PL(d),
    \label{eq:rsrp-sim}
\end{equation}

\noindent where $P_{\mathrm{ref}}$ is the configured reference-signal power and $PL(d)$ is the path loss associated with the UE--cell distance.

The \texttt{noise\_spd} parameter defines the background noise spectral density, with a default value of \(-174~\mathrm{dBm/Hz}\). Combined with the received signal level, it determines the downlink SNR experienced by the UE. 
On the uplink, the channel emulator applies 3GPP-based UE transmit power control and compensates for the attenuation of the physical RF path, allowing the signal received at the gNB to reflect the configured propagation conditions. Further details are provided in Appendix~\ref{app:channel-emulation}.

\subsection{5G Radio and Channel Configuration}

The evaluation scenario comprises four NR cells provided by the three gNB platforms described in~\autoref{subsec:testbed-equipment}. All cells have a SISO configuration, and the corresponding NR cell parameters are depicted in~\autoref{tab:radio-channel-config}.

\begin{table}
\centering
\begin{threeparttable}
\caption{NR cell and channel emulator configuration.}
\label{tab:radio-channel-config}

\footnotesize
\setlength{\tabcolsep}{2pt}
\begin{tabular*}{\columnwidth}{@{\extracolsep{\fill}}ccccccc@{}}
    \toprule
    \multicolumn{4}{c}{NR cell configuration} &
    \multicolumn{3}{c}{Channel emulator} \\
    \cmidrule(lr){1-4}
    \cmidrule(lr){5-7}
    \multirow{2}{*}{PCI} &
    \multirow{2}{*}{NR-ARFCN} &
    BW &
    \multirow{2}{*}{RF port} &
    $P_{\mathrm{ref,orig}}$ &
    $P_{\mathrm{ref,cfg}}$ &
    Est. radius \\
    & & [MHz] & & [dBm] & [dBm] & [m] \\
    \midrule
    400 & 658668 & 40 & UBX A
        & $-45$ & $-20$ & $\sim$300 \\
    401 & 662666 & 40 & UBX B
        & $-45$ & $-20$ & $\sim$300 \\
    402 & 756800 & 20 & Main RF
        & $2$ & $-10$ & $\sim$550 \\
    403 & 632628 & 40 & UBX A
        & $-45$ & $-10$ & $\sim$550 \\
    \bottomrule
\end{tabular*}

\begin{tablenotes}[flushleft]
    \scriptsize
    \item[] PCIs 400 and 401 correspond to NW600, PCI 402
    to CableFree, and PCI 403 to NW2000. The usable coverage radius (Est. radius) was estimated based on RSRP levels of $-128.4$~dBm for PCIs 400 and 401 and $-128.3$~dBm for PCIs 402 and 403.
\end{tablenotes}
\end{threeparttable}
\vspace{-5mm}
\end{table}

Neighbor relations were defined among all cells to support handovers throughout the scenario. The cells with PCI 400 and 401 belong to the same gNB, allowing intra-gNB handovers, while inter-gNB handovers with the remaining cells are handled through the configured Xn interfaces. Mobility management employed RSRP-based measurement events A1 and A2, with thresholds of $-60$ and $-70$~dBm, respectively, and A3 with a $3$~dB offset. Hysteresis was configured at $5$~dB for A1 and $0$~dB for A2 and A3, with a common Time To Trigger (TTT) of $100$\,ms. Measurement-gap pattern~0 was also configured for inter-frequency measurements. 

The channel emulator parameters were subsequently adapted to the physical RF configuration of the testbed. For the uplink, \texttt{ul\_power\_attenuation} was set to \(50~\mathrm{dB}\) for all cells, providing an approximation of the analog attenuation introduced by the corresponding RF paths between the UEsimbox and the gNB cells.
For the downlink, the \texttt{ref\_signal\_power} values used by the channel emulator were manually defined instead of using the original reference-signal powers automatically derived by each Amarisoft gNB, reported as \(P_{\mathrm{ref,orig}}\) in \autoref{tab:radio-channel-config}. The selected values, denoted by \(P_{\mathrm{ref,cfg}}\), were configured in the UEsimbox for each cell. As described by the simulated RSRP relation in \autoref{eq:rsrp-sim}, together with the path-loss model in \autoref{eq:path-loss}, modifying \(P_{\mathrm{ref,cfg}}\) provides direct control over the virtual coverage of each cell. 

\begin{figure}
    \centering
    \includegraphics[width=.8\columnwidth]{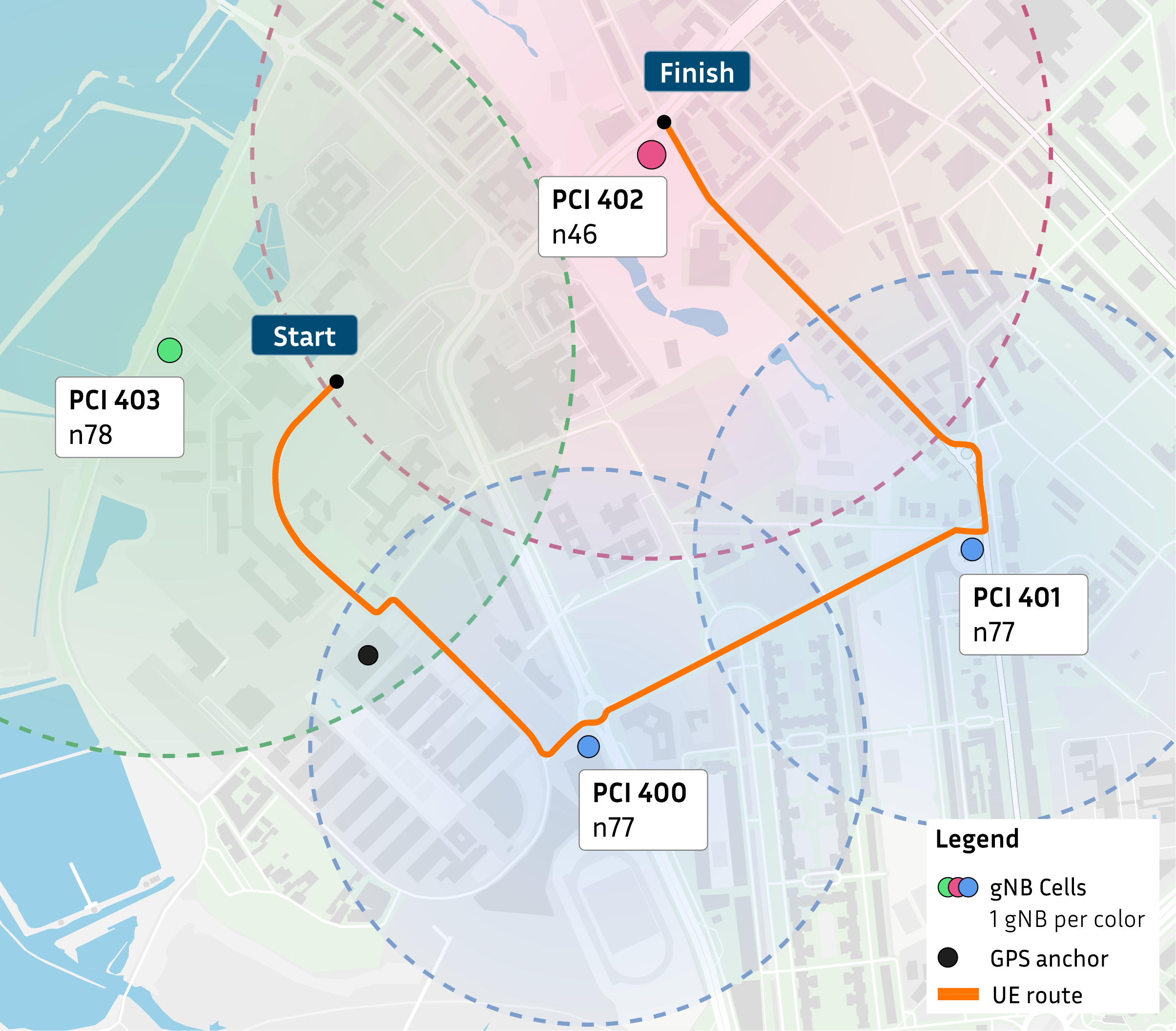}
    \caption{Baseline scenario showing the GPS anchor, cell positions, estimated usable coverage regions, and vehicle route.}
    \label{fig:baseline-map}
    \vspace{-3mm}
\end{figure}

The position of each cell in the channel emulator was selected to correspond to \ac{atcll}~\cite{10083171} smart lamppost locations within the considered urban area. The geographic coordinates of these locations were converted to the local coordinate system of the channel emulator using a predefined GPS anchor as the reference origin, with \(4~\mathrm{m}\) added to the original altitude of each GPS coordinate to represent the pole height. Based on this spatial configuration, a vehicle route was defined for the baseline scenario to traverse the coverage regions of all configured cells, allowing the effects introduced by the channel emulator and the resulting handover behavior to be observed throughout the route. The resulting baseline scenario is illustrated in \autoref{fig:baseline-map}. 

\section{Results and Discussion}
\label{sec:results}

The datasets and configuration files supporting the reproducibility of this evaluation are available in~\cite{joao_2026_24694474}.

\subsection{NDT System Evaluation}
\label{subsec:ndt-evaluation}

\begin{figure}
    \centering
    \includegraphics[width=.9\columnwidth]{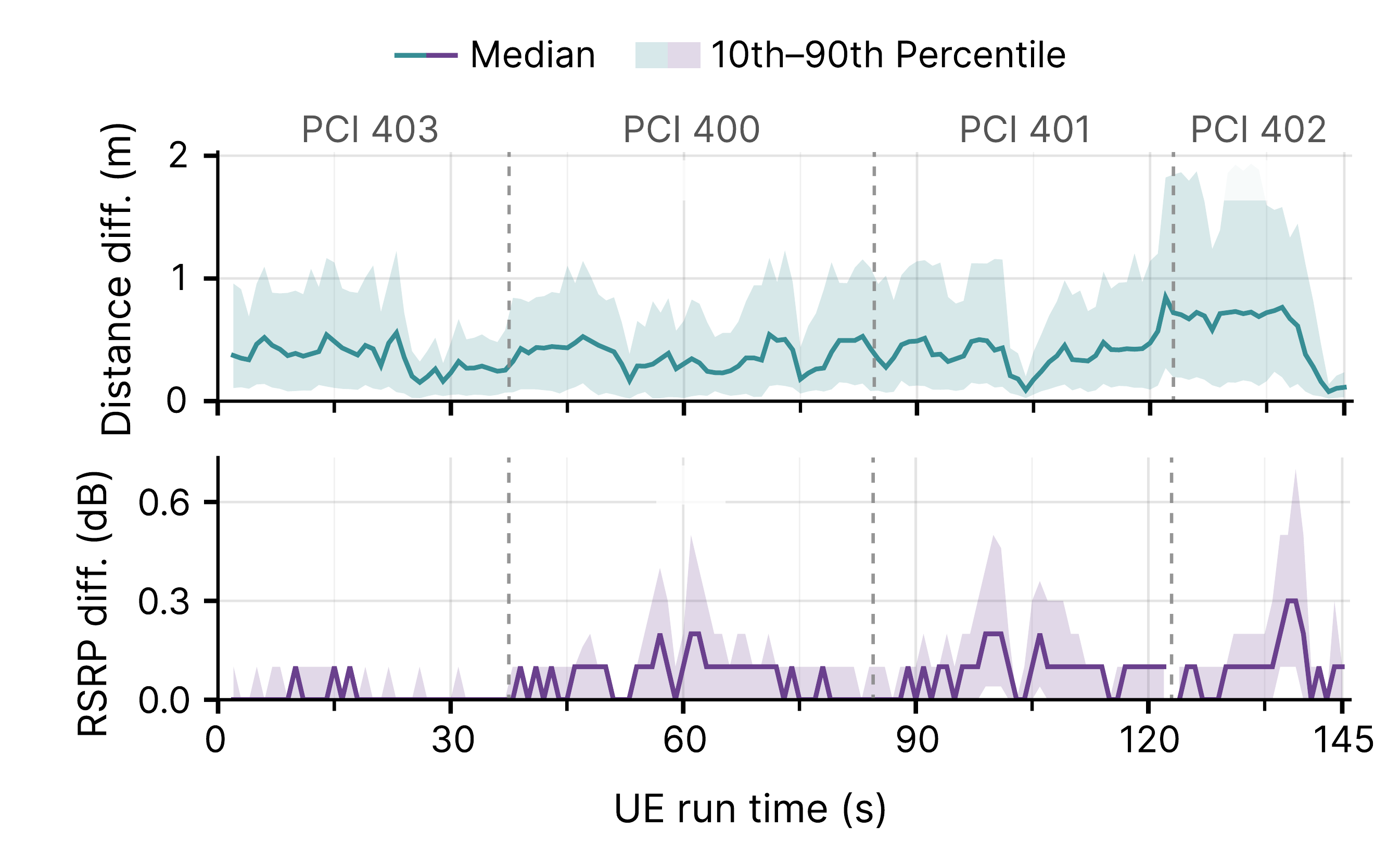}
    \caption{Pairwise differences in collected horizontal positions and RSRP across 45 possible pairs of ten runs with identical scenario parameters.}
    \label{fig:measurement-reproducibility}
    \vspace{-3mm}
\end{figure}

The NDT system was evaluated from three perspectives: mobility fidelity, scalability, and measurement reproducibility. The first study assesses the accuracy of the mobility trajectories generated by SUMO and reproduced within the UEsimbox, while the second evaluates the execution time and collected data volume for different numbers of physical and logical UEs. Finally, as described in \autoref{sec:implementation}, the NDT incorporates several mechanisms to support reproducible scenario execution. At the measurement collection level, however, variations in network communication, API response times, and task scheduling may cause samples to be acquired at slightly different instants across runs with identical scenario parameters. The third study evaluates the extent of this variability and its impact on the collected measurements.

To evaluate the consistency of the mobility pipeline, physical UE~1 was mapped to a single logical UE, represented by a vehicle, which followed the predefined baseline route illustrated in \autoref{fig:baseline-map}. During the experiment, the position of the vehicle in SUMO and the position of the corresponding UE reported by the UEsimbox were collected at \(10~\mathrm{Hz}\), while mobility updates to the UEsimbox were maintained at \(1~\mathrm{Hz}\). To align both position streams in time, a clock offset estimated from API request--response timestamps was applied to the UEsimbox samples, and the SUMO positions were linearly interpolated at the adjusted instants. 

\begin{table}
    \centering
    \caption{Horizontal and absolute vertical position differences between the SUMO and UEsimbox trajectories.}
    \label{tab:mobility-consistency}
    \footnotesize
    \setlength{\tabcolsep}{6pt}
    \begin{tabular}{lcc}
        \toprule
        Statistic & Horizontal [m] & Vertical [m] \\
        \midrule
        Median  & 0.532 & 0.005 \\
        Mean    & 0.758 & 0.017 \\
        P95     & 2.270 & 0.069 \\
        Maximum & 8.020 & 0.421 \\
        \bottomrule
    \end{tabular}
\end{table}

The position differences obtained along the route are summarized in \autoref{tab:mobility-consistency}, showing predominantly sub-meter horizontal deviations and considerably smaller vertical deviations. The larger horizontal differences were mainly associated with changes in vehicle heading, increasing from an average of \(0.485~\mathrm{m}\) for heading changes below \(5^\circ\) to \(2.698~\mathrm{m}\) for changes above \(45^\circ\), an effect mainly attributable to the \(1~\mathrm{Hz}\) mobility update rate applied to the UEsimbox.

\begin{table}
    \centering
    \caption{Scalability results for individual runs, reporting execution duration and the size of the collected 5G-only metrics dataset.}
    \label{tab:scalability-results}
    \footnotesize
    \setlength{\tabcolsep}{4pt}
    \renewcommand{\arraystretch}{0.9}
    \begin{tabular}{cccc}
        \toprule
        \multirow{2}{*}{Physical UEs} &
        \multirow{2}{*}{Logical UEs} &
        Run duration &
        Dataset size \\
        & & [min] & [GB] \\
        \midrule
        8  & 1,000  & 257 & 0.573 \\
        16 & 1,000  & 128 & 0.449 \\
        32 & 1,000  & 71  & 0.393 \\
        64 & 1,000  & 43  & 0.388 \\
        64 & 5,000  & 184 & 1.887 \\
        64 & 10,000 & 353 & 3.887 \\
        \bottomrule
    \end{tabular}
    \vspace{-3mm}
\end{table}

The scalability of the NDT was evaluated by varying both the number of physical UEs available for execution and the number of logical UEs represented during a run. The resulting execution times and 5G dataset sizes are summarized in \autoref{tab:scalability-results}. For a fixed population of 1,000 logical UEs, increasing the number of physical UEs from 8 to 64 reduced the run duration from 257 to 43 minutes. Despite representing the same number of logical UEs, the dataset size decreased from \(0.573~\mathrm{GB}\) to \(0.388~\mathrm{GB}\). This occurs because the Data Collector also periodically retrieves global statistics from the UEsimbox and the gNBs, causing longer runs to accumulate more of these measurements.

Throughout these runs, the assignment of logical UEs to physical UEs was also monitored, confirming that every logical UE received an assignment, and that no assignment inconsistencies were detected. It was also observed that approximately 2\% of the gNB samples in each run were discarded due to unresolved IMSI mappings in the Radio Identity Cache. Such situations may occur, for instance, when gNBs temporarily retain outdated UE contexts following disconnections or when radio identities change during handovers.

Measurement reproducibility was assessed through ten independent runs of the baseline scenario using identical parameters. At each time instant, absolute pairwise differences in distance and RSRP were calculated across all 45 possible run pairs. The median and the 10th--90th percentile range of these differences over time are presented in \autoref{fig:measurement-reproducibility}.

Despite following the same mobility trajectory, most samples collected at corresponding seconds across runs were associated with slightly different UE positions. These positional differences contribute directly to variations in the measured RSRP, given the distance-dependent path-loss model defined in \autoref{eq:path-loss}, and may consequently affect other radio and performance metrics collected throughout the run. Temporal differences were also observed around handover events, where samples collected in some runs already corresponded to the target cell, while those in others were still associated with the previous serving cell. 

\subsection{5G Network Performance Analysis}
\label{subsec:5g-performance-analysis}

\begin{figure}
    \centering
    \includegraphics[width=.85\columnwidth]{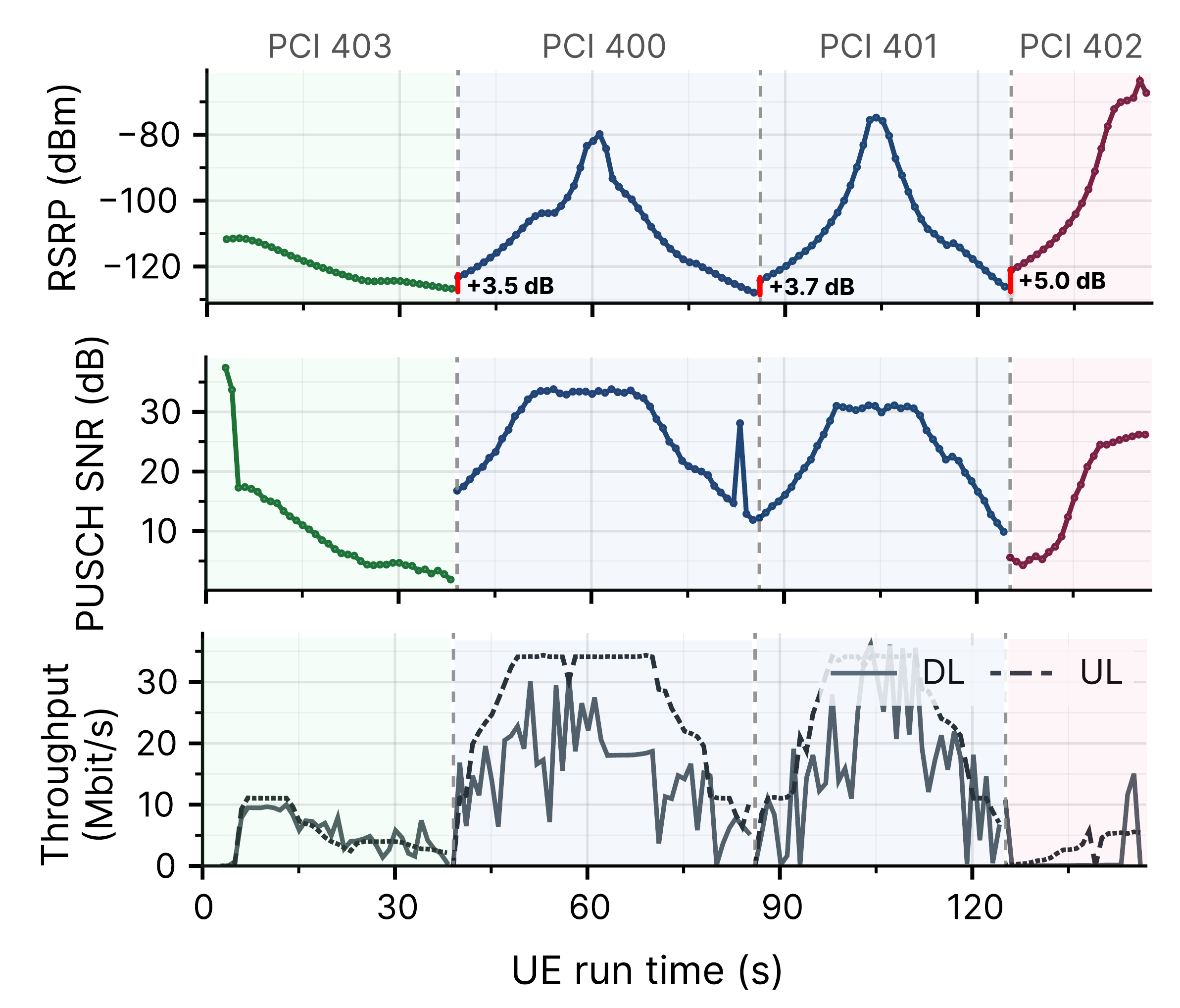}
    \caption{Evolution of radio conditions for a single vehicle in the baseline scenario under bidirectional TCP traffic.} 
    \label{fig:baseline-scenario}
    \vspace{-3mm}
\end{figure}

The baseline scenario illustrated in \autoref{fig:baseline-map} was used to evaluate the behavior of the channel emulator and the ability of the proposed NDT to capture and correlate the resulting radio measurements, handover behavior, and network performance, as presented in \autoref{fig:baseline-scenario}.
The observed handovers are consistent with the configured A3 offset of 3\,dB. For all three handovers, the difference between the last RSRP sample of the previous serving cell and the first sample of the target cell exceeds this offset, with differences of 3.5, 3.7, and 5.0\,dB, respectively. The variations in radio conditions are also reflected in the downlink throughput. As the \ac{ue} moves away from the cell with PCI~401, the RSRP decreases from approximately $-75$ to $-128$~dBm, with downlink throughput decreasing from approximately 35\,Mbit/s to below 10\,Mbit/s. 


\begin{figure}
    \centering
    \includegraphics[width=1\columnwidth]{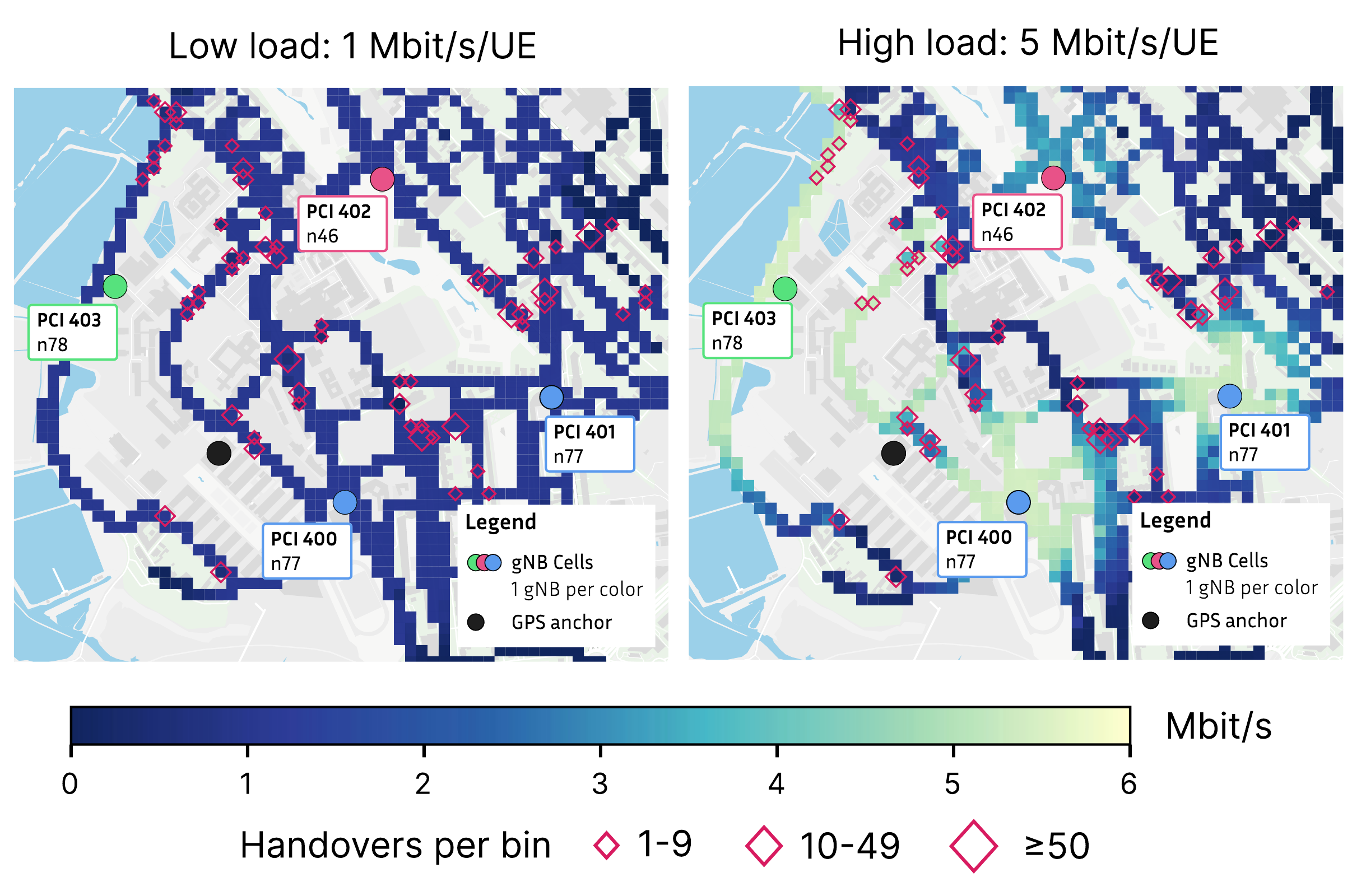}
    \caption{Spatial distribution of DL PHY throughput and handovers
    for 1,000 vehicles.} 
    \label{fig:load-comparison}
    \vspace{-3mm}
\end{figure}

Beyond individual UE analysis, the proposed \ac{ndt} enables the spatial assessment of network performance under different traffic demands. For this purpose, two runs were conducted using 64 physical UEs and 1,000 logical UEs. The observed area was divided into $25 \times 25$\,m spatial bins, each representing the median of the individual UE median DL PHY throughput values.
As shown in \autoref{fig:load-comparison}, increasing the configured UDP rate by a factor of 5 reveals regions where the network struggles to sustain the requested throughput, resulting in a median throughput ratio of only 2.11 across the spatial bins, and an increase in mean DL PHY throughput aggregated across the four cells from 36.1 to 108.1\,Mbit/s, based on their duration-weighted averages. The global gNB statistics complement this analysis by providing insight into cell resource utilization and measured throughput. Under high load, the cell with PCI~402 (20\,MHz) presented higher DL resource utilization than PCI~401 (40\,MHz), at 71.7\% and 68.6\%, respectively, despite achieving a considerably lower mean time-averaged DL PHY throughput of 23.26\,Mbit/s compared with 42.25\,Mbit/s.
Alongside the throughput distribution, the representation of handover locations enables the identification of regions where serving-cell transitions frequently occur. The dispersion of these observations may result from differences in vehicle trajectories and speeds, and from the sampling interval.

\section{Conclusions and Future Work}
\label{sec:conclusion_and_future_work}

This paper presented a mobility-aware \ac{ndt} integrating SUMO with full-stack \ac{ue} emulation and hardware-backed 5G infrastructure. Building upon our previous work~\cite{VALENTE2026108550}, the proposed solution extends experimentation to the radio layer, enabling mobility performance analysis and measurement-triggered handovers across four cells. The mobility integration achieved horizontal position deviations within 2.27\,m for 95\% of observations.
The platform successfully orchestrated 10,000 logical \acp{ue} using 64 physical \acp{ue} without detected assignment inconsistencies. Increasing the available physical \acp{ue} from 8 to 64 yielded an approximately sixfold execution speedup. 
Spatial performance analysis further demonstrated the ability to identify capacity constraints and handover regions under varying traffic demands, with a fivefold increase in offered traffic.

Future work will extend the supported mobility profiles acquired from the \ac{atcll}~\cite{10083171} and represent them using SUMO, enable emulation of mission critical scenarios, explore dynamic \ac{ue} allocation to improve resource utilization, and introduce closed-loop network management, allowing collected measurements to inform network configuration.


\section*{Acknowledgment}

This work was supported by the EU’s HE research and innovation programme HORIZON-JU-SNS-2023 under the 6G-PATH project (Grant No. 101139172).


\appendices

\section{Complementary Implementation Details}
\label{app:implementation-details}

\subsection{Simulation Initialization and Readiness}
\label{subapp:simulation-initialization}

\begin{figure}[H]
    \centering
    \includegraphics[width=1\columnwidth]{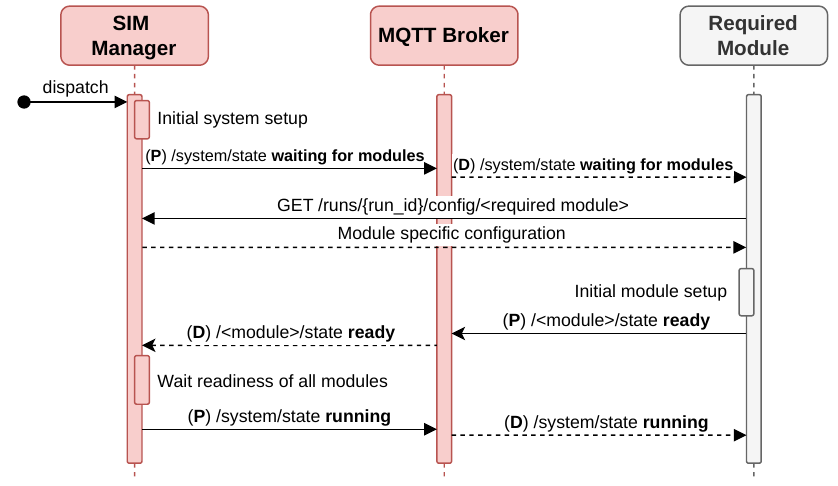}
    \caption{Initial setup and readiness sequence coordinated by the centralized Manager to synchronize system startup. \mbox{(P) -- MQTT Publish}; \mbox{(D) -- MQTT Delivery}.}    
    \label{fig:readiness}
\end{figure}

As shown in \mbox{\autoref{fig:readiness}}, after completing its initial setup, the Manager sets the system state to \mbox{\emph{waiting-for-modules}} and publishes the new state through the MQTT broker, initiating the readiness process across the required modules. Upon receiving the \mbox{\emph{waiting-for-modules}} state, each required module retrieves its run-specific configuration from the Manager through the corresponding HTTP endpoint. The module then uses this information to initialize its internal components and verify the availability of its required dependencies. Once initialization is successfully completed, the module publishes its \emph{ready} state through MQTT, which is delivered back to the Manager. Each required module also configures an MQTT Last Will message on its state topic, so that an unexpected disconnection is reported as an \emph{offline} state. 

\subsection{Data Persistence and Visualization}
\label{subsec:implementation_storage}

To support the persistence of the data generated during a simulation run, the \emph{Data Storage} module provides the storage backends used by the system. It is composed of a TimescaleDB instance, a SQL time-series database used to store the metrics associated with each logical UE and its corresponding cell measurements, and a Grafana Loki instance used to store the logs generated by the traffic services.

The collected metrics and logs can then be exposed and visualized through the \emph{Data Visualization} module, which relies on a Grafana instance to consume the different data sources provided by the system. The provisioned dashboards combine the stored metrics and traffic service logs from the Data Storage module, allowing the simulation data to be explored at different levels, from an overview of the complete run to the information associated with an individual logical UE. In addition, the \emph{Data Visualization} module provides a live view of the position of each logical UE by consuming the position updates published by the Data Collector over MQTT.

The Traffic Generator also provides observability of the logs produced by each traffic service through a Grafana Alloy instance deployed alongside the module. After creating a service container, the module registers its container identifier with metadata describing the simulation run, logical UE, physical UE, and type of traffic service in a dynamic target file monitored by Alloy. Based on these targets, Alloy collects the standard output and error streams of each container through the Podman API and forwards the resulting logs to the Data Storage module. When the container is removed, its corresponding entry is also removed from the Alloy target file.

\subsection{Logical UE Assignment}

Each mobility profile is assigned according to a configurable set of \(M\) mobility profiles, with corresponding weights \(w_m\), where
\begin{equation}
\mathcal{M}=\{m_1,m_2,\ldots,m_M\},
\qquad
\sum_{m\in\mathcal{M}} w_m = 1.
\label{eq:mobility_profile_weights}
\end{equation}

For each profile \(m\), the Manager determines the number of logical UEs \(L_m\) to be assigned according to the corresponding profile weight \(w_m\), using the largest-remainder method to preserve the configured profile distribution.


The mobility profiles are assigned to the logical UEs according to the round-robin execution order of the physical UEs. At each step, the next logical UE in this order is assigned a mobility profile using a seeded weighted selection.
Let \(R_m(i)\) denote the number of logical UEs that still need to be assigned to profile \(m\) before processing the $i$-th logical UE, with
\begin{equation}
R_m(1)=L_m.
\label{eq:remaining_profile_assignments}
\end{equation}

The probability of selecting profile \(m\) for the \(i\)-th logical UE is
\begin{equation}
P(m\mid i)=
\frac{R_m(i)}
{\sum_{k\in\mathcal{M}}R_k(i)}.
\label{eq:profile_selection_probability}
\end{equation}

A traffic service is also assigned to each logical UE using the same weighted assignment procedure, but independently within each mobility profile, considering only the \(L_m\) logical UEs assigned to profile \(m\).

\section{Channel Emulation at the Radio Interface}
\label{app:channel-emulation}

On the downlink, the resulting path loss and fading conditions affect the packet error behavior of the PDSCH and PDCCH and the UE-side radio measurements, including RSRP and CSI. On the uplink, the UEsim applies the configured channel conditions independently to each emulated \ac{ue}'s signal within its digital signal processing chain, before transmission through the corresponding SDR interface. This allows the signal received by the connected gNB to reflect the simulated path loss and, when configured, fading conditions. Since this processing is performed within the UEsimbox, the channel emulation remains transparent to the connected gNB, which continues to interact with the emulated \acp{ue} through the regular radio interface.

For the uplink, enabling the channel emulator also enables UE transmit power control, such that the transmitted power follows the corresponding 3GPP power-control procedures. The resulting simulated UE transmit power varies with the radio conditions of the virtual UE--cell link, including the simulated path loss, and is limited by the configured maximum transmit power, set to \(23\,\mathrm{dBm}\) by default.

To reproduce the simulated uplink conditions over the physical RF connection, the channel emulator accounts for the actual analog attenuation between the UEsimbox and the gNB through the \texttt{ul\_power\_attenuation} parameter. The resulting power transmitted by the SDR is therefore given by
\begin{equation}
    P_{\mathrm{TX,SDR}}
    =
    P_{\mathrm{TX,sim}}
    -
    PL(d)
    +
    A_{\mathrm{UL}},
\end{equation}
where \(P_{\mathrm{TX,sim}}\) is the simulated UE transmit power determined by the 3GPP power-control procedure, \(PL(d)\) is the path loss associated with the virtual UE--cell link, and \(A_{\mathrm{UL}}\) represents the actual attenuation of the physical uplink path. By compensating for the attenuation of the analog path, the power observed at the gNB reflects the level expected from the emulated propagation conditions.

\bibliography{bib/references}

\end{document}